\documentclass[aps,pra,onecolumn,superscriptaddress,nofootinbib]{revtex4-2}

\usepackage[T1]{fontenc}
\usepackage{amsmath,amssymb,amsthm}
\usepackage{graphicx}
\usepackage{xcolor}
\usepackage{tikz}
\usepackage{float}
\usepackage{colortbl}
\usepackage[colorlinks=true, linkcolor=blue, citecolor=blue, urlcolor=blue]{hyperref}
\usetikzlibrary{arrows.meta}

\newtheorem{theorem}{Theorem}
\newtheorem{corollary}{Corollary}[theorem]
\newtheorem{lemma}{Lemma}
\theoremstyle{definition}
\newtheorem{definition}{Definition}
\theoremstyle{example}
\newtheorem*{example}{Example}

\newcommand{\mc}[1]{\mathcal{#1}}
\newcommand{\dg}{\dagger}
\newcommand{\tx}[1]{\mathrm{#1}}

\newcommand{\ket}[1]{\lvert #1\rangle}
\newcommand{\bra}[1]{\langle #1\rvert}

\providecommand{\ra}{\rightarrow}
\providecommand{\then}{\Rightarrow}

\begin{document}

\title{On Lindblad dynamics under normalized generators}

\author{Alfonso Fern\'{a}ndez de Bobadilla}
\thanks{These authors contributed equally to this work.}
\affiliation{Faculty of Physics, Astronomy and Applied Computer Science, Jagiellonian University, ul. {\L}ojasiewicza 11, 30-348 Krak\'{o}w, Poland}

\author{Guillem M\"{u}ller-Rigat}
\thanks{These authors contributed equally to this work.}
\affiliation{Faculty of Physics, Astronomy and Applied Computer Science, Jagiellonian University, ul. {\L}ojasiewicza 11, 30-348 Krak\'{o}w, Poland}

\author{Mykhailo Hontarenko}
\affiliation{Faculty of Physics, Astronomy and Applied Computer Science, Jagiellonian University, ul. {\L}ojasiewicza 11, 30-348 Krak\'{o}w, Poland}
\affiliation{Doctoral School of Exact and Natural Sciences, Jagiellonian University, ul. {\L}ojasiewicza 11, 30-348 Krak\'{o}w, Poland}

\author{Karol \.{Z}yczkowski}
\affiliation{Faculty of Physics, Astronomy and Applied Computer Science, Jagiellonian University, ul. {\L}ojasiewicza 11, 30-348 Krak\'{o}w, Poland}
\affiliation{Center for Theoretical Physics, Polish Academy of Sciences, Al. Lotnik\'{o}w 32/46, 02-668 Warszawa, Poland}

\begin{abstract}
We introduce a framework to quantify the cost of implementing Lindblad dynamics based on the operator norms of the corresponding generators, which can be regarded as a resource. In particular, we present lower bounds on the conversion time under Lindblad dynamics, subject to a fixed budget quantified by weighted norms that assign different prices to the Hamiltonian and dissipative contributions. Our bounds apply to open quantum systems of arbitrary dimensions, some do not require full information about the state, and capture both the cost of the unitary orbit and the boundary effects associated with changes in state rank, diverging whenever the target state has lower rank than the initial state.\end{abstract}

\maketitle

\section{Introduction}

Half a century ago, Lindblad~\cite{Lindblad1976} and Gorini, Kossakowski, Sudarshan~\cite{Gorini1976} introduced quantum dynamical semigroups, which laid the foundations for Markovian evolution in open quantum systems~\cite{Breuer2007, Rivas2012}. Since then, the understanding of open quantum systems has increased notably. For instance, geometrical methods have been proposed to establish a correspondence between Lindbladians and their steady state~\cite{Baumgartner2008}. In the context of quantum control~\cite{DAlessandro2021}, the minimal amount of dissipation required to make any state reachable from any other state has been investigated~\cite{Cai2025}. On the experimental side, techniques enable to tame the dissipation in systems ranging from trapped ions~\cite{Barreiro2011} to mechanical oscillators~\cite{Tth2017}. Such engineered dissipative dynamics is harnessed to prepare complex entangled states useful to simulate many-body physics~\cite{Diehl2008, Mi2024}, and for computing applications~\cite{Verstraete2009}. In this setting, a central question is to determine necessary or sufficient conditions under which one state can be converted into another via Lindblad dynamics, given a finite amount of time and resources to implement the process.

\

One of the early answers to this question comes from quantum speed limits. While initially formulated for pure states and Hamiltonian dynamics -- where it is possible to upper bound the reachable sets if the expectation value~\cite{Margolus1998} or the variance~\cite{Mandelstam1991} of the Hamiltonian against the initial state is fixed -- now a large body of literature exists on different formulations of quantum speed limits, depending on which quantities are held fixed (see e.g.~\cite{Ness2022} for constraints on the Hamiltonian's spectrum, that is, the energy levels or the recent work~\cite{Srivastav2025}). These speed limits are significantly less tight or explicit for mixed states, even under Hamiltonian dynamics (see~\cite{Campaioli2018} for some improvements). Open systems and Lindblad dynamics have also been addressed in this framework~\cite{Taddei2013, DelCampo2013, Funo2019}, in close connection with the related fields of dissipative quantum control ~\cite{nielsen2006optimal,caneva2009optimal,Verstraete2009} and the quantum brachistochrone approach \cite{Carlini2006,Carlini2008,wang2014quantum}.
It is well known that bounded Lindblad generators cannot reduce the rank of a given initial state~\cite{BaumgartnerNarnhofer2008II}, a feature we will refer to as the ``boundary effect''. This effect has direct operational relevance, as it limits state convertibility under bounded resources and finite experimental timescales. It is therefore important to understand how conversion costs diverge as the target approaches lower-rank states. However, quantum speed limits often fail to capture this boundary effect, yielding finite lower bounds even for rank-decreasing transitions. This is the case, for instance, for entropy-production-based bounds~\cite{VuHasegawa2021} and bounds based on the eigenvalues of the initial and target states~\cite{BaumgartnerNarnhofer2008II,VuSaito2025}. While these provide explicit expression for the convertibility costs, the fact that only the spectra are invoked means that for initial and target on the same unitary orbit, the lower bound is trivially zero.

\

In this work, we introduce an alternative approach to quantum speed limits by imposing state-independent constraints on the dynamics -- expressible through bounds on suitable norms of the corresponding Lindblad generators -- which captures the boundary effect and avoids the mentioned degeneracy on the unitary orbits. In particular, we introduce a family of additive weighted norms on the generators that assign different prices to the Hamiltonian and dissipative contributions, which are treated as resources. This framework allows us to investigate how the relative prices of these resources exclude possible state conversions favoring different allocations of resources between the two parts. Moreover, as a byproduct of our bounds, we derive new conditions for conversion with finite resources, which are more stringent than rank conditions when only dissipative dynamics is allowed. Next, it is worth mentioning that our speed limits apply to mixed quantum states of arbitrary dimension and can be formulated using only minimal information about the state, such as its smallest eigenvalue or its expectation value with respect to a given observable.

Before proceeding, we report that similar generator-norm-induced bounds have been reported in the companion publications~\cite{Horendal2026, Bobadillatoday}. In particular exact time-optimal conversion strategies for a single qubit subject to unital Lindblad dynamics are established in~\cite{Bobadillatoday}.

\section{Setting the scene}
\label{sec:prelims}

Let us start by reviewing notions of quantum Markov dynamics, specifying along the way the notation to be used in the paper. 

\subsection{Lindblad dynamics}
\label{sec:Lindblad}

A \textit{quantum channel} $\Phi_t$ --  a completely positive, trace-preserving (CPTP) map on the quantum state space $\Omega_N$ -- describes the most general way in which a quantum system may evolve in time, sending states at $t=0$ to states at a later time, $\rho(t) = \Phi_t(\rho(0))$. A notable class of evolution, pervasive among Quantum Optics, Thermodynamics and quantum information science, is that of Lindblad dynamics, which naturally describes systems weakly coupled to a ``memoryless'' environment~\cite{Breuer2007}. In this case, the channels form a \textit{Quantum Markov Semigroup}, $\Phi_t=e^{t\mc{L}}$ -- hence the dynamics admits a precise time-local expression $\dot \rho = \mc{L}(\rho)$ -- in terms of a superoperator $\mc{L}$ of a concrete form, called its GKLS (or Lindblad) generator in honour of V. Gorini, A. Kossakowski, G. Lindblad and G. Sudarshan, whom first characterized them in \cite{Lindblad1976,Gorini1976}.




\begin{definition}[Lindblad dynamics]
    A quantum system undergoes Lindblad (or GKLS) evolution when, in its time development, satisfies the master equation
    \begin{eqnarray}\label{eq: Lindblad_eq+semigroup_solution}
        \frac{d\rho}{dt} = \mc{L}(\rho) := -i[H,\rho] + \sum_{i=1}^{N^2-1}\!\gamma_{i}\!\left(L_i  \rho  L_i^\dg - \frac{1}{2}\{L_i^\dg L_i, \rho \}\right),
    \end{eqnarray}
    with formal solution $\rho(t)=e^{t\mc{L}}\rho(0)$. The -- so called -- \textit{Lindblad generator} $\mc{L}$ splits into a standard hamiltonian contribution, $-i[H,\rho]$, and a dissipative piece, which can be expanded in terms of an orthonormal set of traceless \textit{jump operators} $L_i$ with corresponding non-negative \textit{decay rates} $\gamma_i$, in a unique way (up to degeneracy of the latter).
\end{definition}
The above formal solution can be interpreted in line with the quantum trajectory tradition. Define the effective Hamiltonian as $H_\tx{eff}:=H-\frac{i}{2}\sum_{i=1}^{N^2-1}\gamma_iL_i^\dg L_i=H-iG$, which incorporates the Hermitian term $H$ plus an anti-hermitian contribution $iG, G\geq 0$ which accounts for dissipation. Then, the solution can be expressed as
\begin{equation}
\label{eq:sol}
    \rho(t) = e^{-itH_\tx{eff}}\rho(0) e^{itH_\tx{eff}^\dagger} + \Delta(t),
\end{equation}
where
\begin{equation}\label{eq: jumpterm}
   \Delta(t) = \int_0^t
    e^{-i(t-s)H_\tx{eff}}\sum_{i=1}^{N^2-1}\gamma_iL_i\rho(s)L_i^\dagger
    {e^{i(t-s)H_\tx{eff}^\dagger}}\,ds 
\end{equation}
Physically, the first part of \eqref{eq:sol} is a sub-normalized state, resulting from the continuous effective evolution due to the non-hermitian $H_\tx{eff}$. On the other hand, $\Delta(t)$ accounts for the possibility of occurrence of discrete quantum jumps $\rho \mapsto L_i\rho L_i^\dg$ at any time during the interval $[0,t]$. Note that the trace of the first term then corresponds to the probability~$p(t) = \mathrm{Tr}(e^{-itH_\tx{eff}}\rho(0) e^{itH_\tx{eff}^\dagger})$ that no jump occurs in $[0,t]$.


\subsection{Quantum speed limits for normalized Lindblad generators}\label{sec: Finsler}

In this work, we want to lower bound the time needed to transform a given initial state into a desired target state via Lindblad dynamics
. Evidently, if arbitrary generators are allowed, such conversions could be achieved arbitrarily fast, but precisely these would also require correspondingly large decay rates and energies. The desire to make quantitative this familiar time-energy tradeoff -- stemming from the role of $\mc{L}$ as the generator of time-evolution -- motivates the introduction of a scalar ``cost'' $C[\mc{L}]$. What could be a good quantifier of such cost? It is reasonable to demand that the cost of any non-zero Lindbladian is always positive, and that it scales linearly when the generator is similarly scaled, $C[\mu \mc{L}]=|\mu| C[\mc{L}]$. If we additionally demand $C[\mc{L}+\mc{L}']\leq C[\mc{L}]+C[\mc{L}']$ reflecting that if two Lindblad generators are accessible, also its sum should be accessible, then the cost quantifier can be expressible as some norm on the space of Lindbladians, $C[\mc{L}]=\|\mc{L}\|$. If we now just consider Lindblad generators with bounded cost, the question of what is the minimum time to joint pairs of states with these dynamics is well-posed.

\begin{definition}[Minimum-time function]
\label{eq:Trhosigmadef}
    The \textit{minimum-time function} between states $\rho,\sigma\in\Omega_{N}$, $T(\rho,\sigma)$, is the smallest time to go from the former to the latter via Lindblad dynamics with bounded cost $\|\mc{L}\|\leq 1$,
    \begin{align}\label{eq: T_min_time}
        T(\rho,\sigma) := \min_{\mc{L}} t ~\tx{ s.t. } ~\sigma = e^{t\mc{L}}\rho ~\tx{ with } ~\|\mc{L}\|\leq 1 .
    \end{align}
\end{definition}
Note that, generally $T(\rho,\sigma)\neq T(\sigma,\rho)$, as is to be expected from its origin in typically irreversible Lindblad dynamics. Furthermore, the time-resource tradeoff can be made most apparent by noting that the problem~\eqref{eq: T_min_time}, is formally equivalent to:
\begin{align}\label{eq: T_min_res}
    T(\rho,\sigma) = \min_{\mc{L}} \|\mc{L}\| ~\tx{ s.t. } ~\sigma = e^{\mc{L}}\rho,
\end{align}
which gives $T(\rho,\sigma)$ the complementary meaning of being the \textit{minimal resource} $\|\mathcal{L}\|$ needed to convert $\rho$ into $\sigma$ in \textit{unit time}.

\

In this paper, we work with resources expressible as the following family of weighted additive infinity norms on the dynamical generators,
\begin{equation}\label{eq: resource_norm}
    \| \mc{L}\|_{\mu,\nu} := {\mu}\|H\|_\infty+\nu\|G\|_\infty, \ \tx{ where } \ \mu,\nu\in(0,\infty)
\end{equation}
where $H$ is the Hamiltonian of $\mc{L}$, taken traceless (without loss of generality), $G= \frac{1}{2} \sum_{i=1}^{N^2-1}\gamma_iL^\dagger_i L_i$ is the dissipative contribution to the effective non-hermitian Hamiltonian that governs the evolution between quantum jumps, and $\|\cdot\|_\infty = \lambda_{\max}(|\cdot|)$ is the Schatten $\infty$-norm (operator norm)
We denote by $T_{\mu, \nu}(\rho, \sigma)$ the minimum-time function~\eqref{eq: T_min_time} induced by the norm \eqref{eq: resource_norm}
, using $T(\rho, \sigma)$ for general observations that do not depend on the particular choice of norm.

Operationally, the norm can be interpreted as generalized measure of the ``energetic cost'' required by the considered dynamics, formed as the linear combination of a first term, quantifying the Hamiltonian contribution as the gap between the absolute largest and mean energies, and a second term, measuring the strength of the dissipative contribution as the largest eigenvalue of the dissipative piece $G$. The prefactors $\mu, \nu$, permit to ``tune'' the importance given to either of the two contributions, and can be interpreted as the price of implementing each type of evolution, Hamiltonian or dissipative. If $\mu\gg \nu$ , small Hamiltonian contributions saturate the permitted resources $\|\mc{L}\|_{\mu, \nu} \leq 1$, while large dissipative generators are allowed, thus appearing as ``cheaper''. On the other hand, situations in which Hamiltonian resources are more affordable but dissipative dynamics are harder to access will be better captured with choices of $\mu$ much smaller than $\nu$. We refer the reader to~\cite{Horendal2026} for an alternative approach where the operational resource is taken to be the Hilbert-Schmidt norm of the generator, instead of our choice~\eqref{eq: resource_norm}. Here, we use the operator norm $\|\cdot\|_{\infty}$ as an illustrative case, but the bound holds for any norm upper-bounding it, for example those obtained replacing $\|\cdot\|_\infty$ by any other Schatten $\alpha$-norm $\|\cdot\|_{\alpha} =\mathrm{Tr}(|\cdot|^{\alpha})^{1/\alpha}$, including the important cases $\alpha=1$ (trace norm) and $\alpha$= 2 (Hilbert-Schmidt norm).

As mentioned above, the goal of this paper is to establish lower bounds on the time-quasi-distances introduced in Definition~\ref{eq:Trhosigmadef}, thereby ruling out the feasibility of certain state conversions under the available resources. Such lower bounds yield immediately outer characterizations of the outgoing reachable sets $\mc{S}^+_t(\rho) = \{\sigma \ \tx{ s.t.} \ T(\rho,\sigma)\leq t\}$ -- all states reachable from $\rho$ in a time at most $t$ -- and incoming reachable sets $\mc{S}^-_t(\rho) = \{\sigma \ \tx{ s.t.} \ T(\sigma,\rho)\leq t\}$ -- all states that can reach $\rho$ in a time at most $t$ with the available resources. From the asymmetry of $T$, that these two sets do not coincide in general.\\

Before discussing the main results, we present a family of Lindbladians that readily display the mentioned asymmetry of $T(\rho,\sigma)$ and the boundary effect.
\begin{example}[Replacer dynamics]
    A replacer Lindbladian \cite{Cooney:2016oop,Cai2025} with steady state $\xi$ and strength $\kappa$ is a purely dissipative generator of the form $\mc{L}(\rho) = \kappa(\xi-\rho)$, and owns its name since its associated semigroup $\Phi_t=e^{t\mc{L}}$ maps any initial $\rho$ to the convex combination
    \begin{equation}
        \rho(t) = e^{-\kappa t}\rho + (1-e^{-\kappa t})\xi
    \end{equation}
    If we consider dynamics due to unit-strength replacer generators -- rather than arbitrary bounded Lindbladians -- the minimum-time function \eqref{eq: T_min_time} has an explicit form that illustrates the expected asymmetry and boundary effect.
    Indeed, it is clear that the replacer Lindbladian converting an initial $\rho$ into a target $\sigma$ in the shortest time will have its invariant state $\xi$ where the ray from $\rho$ to $\sigma$ intersects the boundary of the state space, the resulting time being\footnote{This minimal-time function is a Funk quasi-distance \cite{Funk1929}. On the quantum -- as well as the classical setting \cite{UsKolmogorov} -- it explicitly becomes the max-relative entropy $T(\rho,\sigma)=\log\lambda_\tx{max}(\sigma^{-1/2}\rho\sigma^{-1/2})$.}
    \begin{eqnarray}
        T(\rho,\sigma) = \log\frac{|\rho-\xi|}{|\sigma-\xi|} = \log\lambda_\tx{max}(\sigma^{-1/2}\rho\sigma^{-1/2})
    \end{eqnarray}
    where $|\cdot|$ is \textit{any} matrix norm. However, if $\rho$ and $\sigma$ exchange roles, the replacer effecting the reverse conversion will have a totally different steady state $\xi'$, see Figure \ref{fig:replacers} $(a)$, resulting in generally asymmetric reachability times, $T(\rho,\sigma)\neq T(\sigma,\rho)$. The boundary effect is also apparent, since the closer the target $\sigma$ is to the boundary (compared to $\rho$), the smaller $|\sigma-\xi|$ will be, thus leading to larger reachability times, see Figure \ref{fig:replacers} $(b)$.
    
    \begin{figure}[h!]
        \centering
        \includegraphics[width=0.65\textwidth]{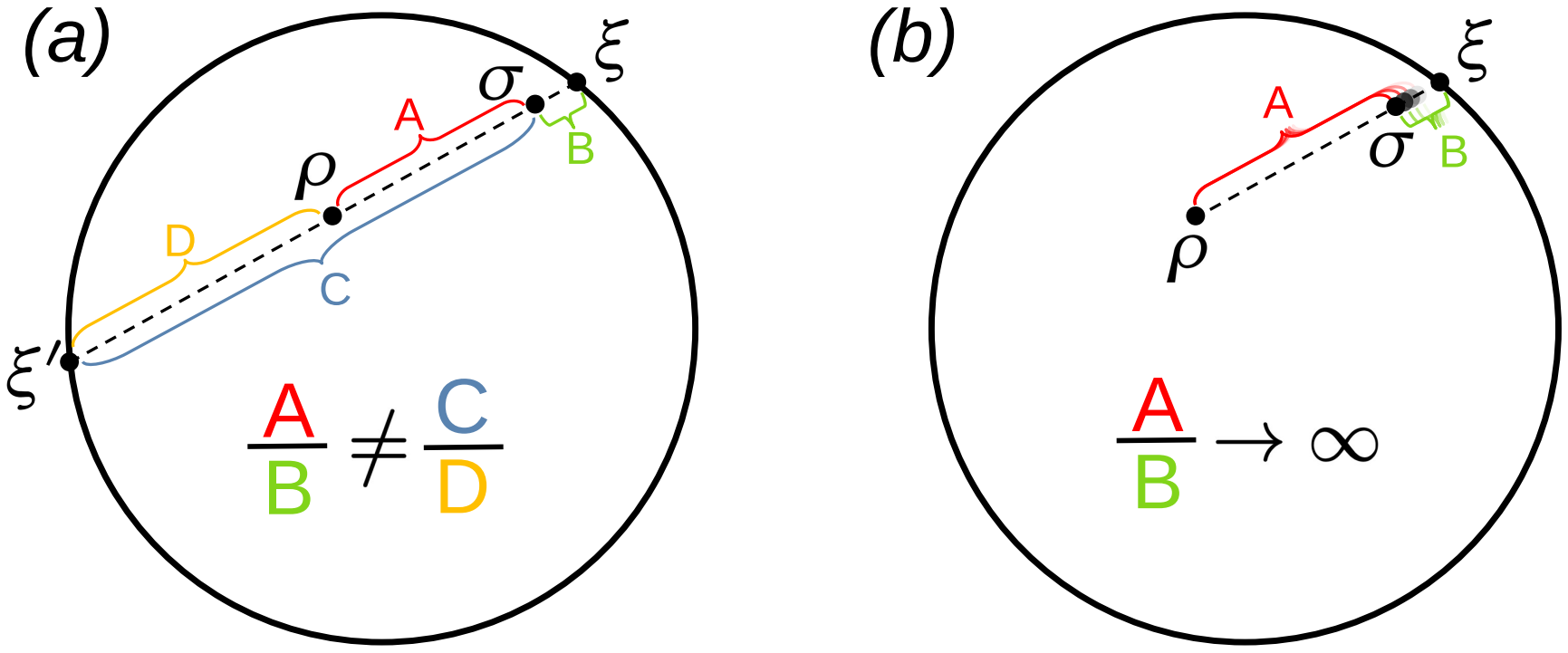}
        \caption{Under replacer dynamics, the asymmetry of the reachability times is manifest in panel $(a)$, since $T(\rho,\sigma) = \log(A/B)\neq\log(C/D)=T(\sigma,\rho)$. Panel $(b)$ shows the boundary effect as $\sigma\rightarrow \xi \Rightarrow T(\rho,\sigma)=\log(A/B)\rightarrow \infty$.}
        \label{fig:replacers}
    \end{figure}
    While a possible Hamiltonian contribution has not been excluded from the example, the asymmetry of the reachability times and the boundary effect persist also in such a more general case. For further details we refer the reader to Appendix~\ref{app:mechmodel}.
\end{example}

\section{Time bounds for Lindblad dynamics}\label{sec: qudit}


In terms of the effective non-hermitian evolution due to $H_\tx{eff}$ and the jump correction $\Delta$, the minimal-time function \eqref{eq: T_min_res} reads
\begin{equation}
\label{eq:GKLS-jumps}
    {T}_{\mu, \nu}(\rho, \sigma)=\inf_{H_\tx{eff}=H+iG} \mu\|H\|_\infty + \nu\|G\|_\infty ~\mathrm{s.t.}~ G\geq 0,~\sigma = e^{-iH_\tx{eff}}\rho e^{iH_\tx{eff}^\dg}+\Delta(1),
\end{equation}
where $\Delta(1)$ depends on the jump operators $\{\gamma_i L_i \}$, see~\eqref{eq: jumpterm}. The convoluted form of the jump term \eqref{eq: jumpterm} in the constraint $\sigma = e^{-iH_\tx{eff}}\rho e^{iH_\tx{eff}^\dg}+\Delta(1)$ complicates the minimization. But noting that it is a positive-semidefinite (PSD) contribution, one may instead optimize only over the simpler no-jump contribution and incorporate the effect of $\Delta(1)$ through the semi-definite constraint $\sigma - e^{-iH_\tx{eff}}\rho e^{iH_\tx{eff}^\dg}\geq 0$. Hence, a lower bound to the minimal time \eqref{eq: T_min_res} is given by
\begin{equation}
\label{eq:first_relax}
    \widetilde{T}_{\mu, \nu}(\rho, \sigma):=\inf_{H_\tx{eff}=H+iG} \mu\|H\|_\infty + \nu\|G\|_\infty ~\mathrm{s.t.}~ G\geq 0,~\sigma - e^{-iH_\tx{eff}}\rho e^{iH_\tx{eff}^\dg}\geq 0.
\end{equation}

\begin{figure}[h]
\centering
\includegraphics[width=\linewidth]{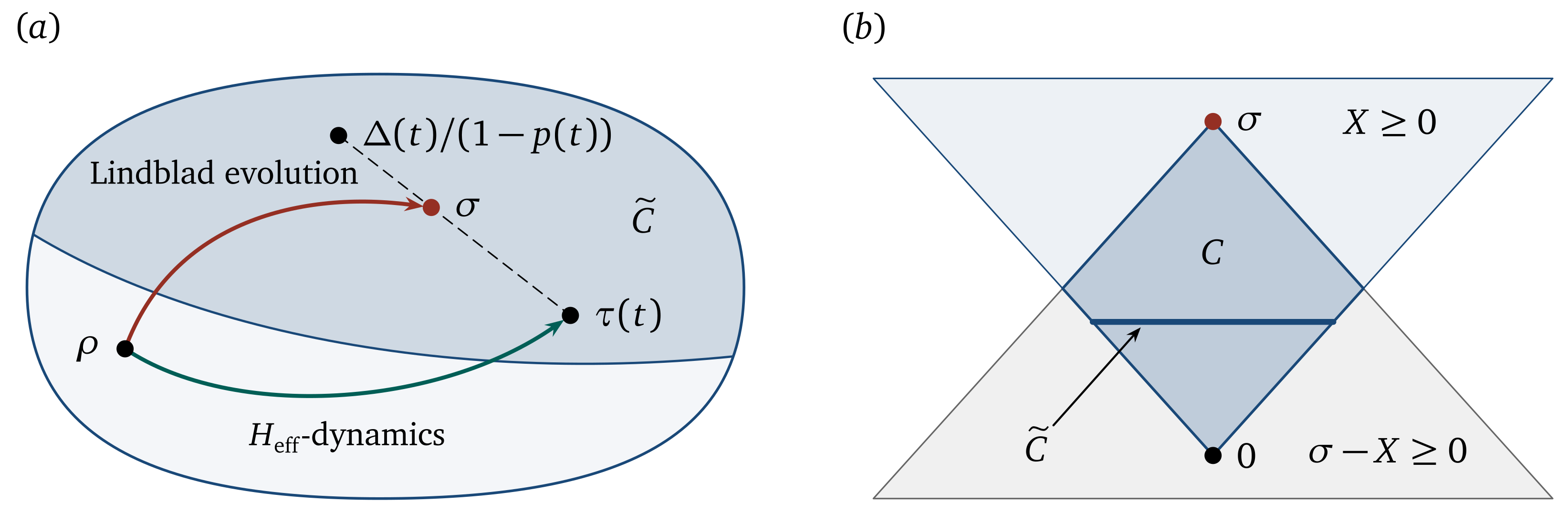}
\caption{$(a)$ Lindblad dynamics in the normalized state space. From~\eqref{eq:sol}, a target state \(\sigma\), reachable from an initial state \(\rho\) at time \(t\) under Lindblad dynamics~\(\eqref{eq: Lindblad_eq+semigroup_solution}\), can always be expressed as a convex combination of a normalized state \(\tau(t):=e^{-iH_{\rm eff}}\rho e^{iH_{\rm eff}}/p(t)\), and a remainder state \(\Delta(t)/(1-p(t))\)~\eqref{eq: jumpterm}, where \(p(t)=\mathrm{Tr}(e^{-itH_{\rm eff}}\rho e^{itH_{\rm eff}^\dagger})\). Constraining the remainder only by $\Delta(t)\geq 0$ leaves the feasible $\tau(t)$ in a set $\tilde{C} = \{\tau(t): \sigma-p(t)\tau(t)\geq 0\}$. $(b)$ Set of unnormalized states, i.e. positive semidefinite operators $X\geq 0$. The set $\tilde{C}$, can be understood as the intersection of $C = \{X: \sigma-X\geq 0,~X\geq 0\}$, with the linear constraint $\mathrm{Tr}(X) = p(t) $, visualized therein as a dark blue line.}
\label{fig:gkls_resource}
\end{figure}

Geometrically, Eq.~\eqref{eq:first_relax} requires the target to lie in the positive semi-definite cone translated by the no-jump state $e^{-iH_\tx{eff}^\dagger}\rho e^{iH_\tx{eff}}$, see Figure~\ref{fig:gkls_resource} for a visualization.

Note that, since non-Hermitian dynamics is rank-preserving, the function \eqref{eq:first_relax} still captures the desired boundary effect, diverging as $\widetilde T_{\mu,\nu}(\rho,\sigma)\ra\infty$ whenever $\tx{rank} \ \rho>\tx{rank} \ \sigma$. In the following, we present lower bounds to the problem of evolution under $\|\mc{L}\|_{\mu,\nu}\leq 1$ for arbitrarily weighted contributions. But before addressing the general case, it is worth analyzing several particular scenarios.



\subsection{Dissipative dynamics with Hamiltonian cost \texorpdfstring{($\mu = \infty$ or $\mu = 0$)}{(mu = infinity or mu = 0)}}

Depending on the availability of Hamiltonian resources, we distinguish two opposite regimes: (\textit{i}) dissipative dynamics with freely-available Hamiltonian driving ($\mu\ra 0,\nu=1$) and (\textit{ii}) dissipative dynamics without Hamiltonian contribution ($\mu\ra\infty,\nu=1$).

\

The first case (\textit{i}), in which the Hamiltonian is free of charge, is related to dissipative quantum control with fast unitary driving~\cite{Malvetti2025}. We employ results by~~\cite{BaumgartnerNarnhofer2008II} from the differential inequality in Proposition~4 of ~\cite{BaumgartnerNarnhofer2008II}, which we restate below. 

\begin{theorem}[Spectral bound]
\label{eq:thmgral}
    The minimum time to convert a quantum state $\rho$ into a target $\sigma$ via Lindblad dynamics with $\|\mathcal{L}\|_{\mu = 0, \nu = 1}\leq 1$ is lower-bounded by
    \begin{equation}
    \label{eq:interm}
        T_{\mu = 0, \nu = 1}(\rho,\sigma) \geq D_\infty^{\rm spec}(\sigma|\rho):=\frac{1}{2}\max \left(0,\max_i \log\left(\frac{\lambda_i^{\downarrow}(\rho)}{\lambda_i^{\downarrow}(\sigma)}\right)\right),
    \end{equation}
where $\lambda_i^{\downarrow}$ are the eigenvalues ordered in an non-increasing manner. 
\end{theorem}
Following the original proof of~\cite{BaumgartnerNarnhofer2008II} applied to our norm. We note that the same ordered eigenvalue ratios enter the bounds of~\cite[Appendix~F.1]{VuSaito2025}.

With natural logarithms, $2D_\infty^{\rm spec}$ is the classical max-relative entropy (or $\infty$-Renyi entropy) of the ordered eigenvalue vectors
~\cite{Datta2009}. 
It follows that it takes infinite time or resources to reduce the rank of the state with Lindblad evolution, while increasing the rank can be achieved with finite resources, i.e. the boundary effect is taken into account \cite{UsKolmogorov}. Of course, by depending only on the spectra, the above bound is degenerate over unitary orbits. 

Case (\textit{ii}) is qualitatively different, as now states on the same unitary orbit are no longer equivalent, and one cannot reduce the problem to a classical setting. Rather, one obtains a criterion that involves the full data of the initial and final states.

\begin{theorem}
\label{thm_diss_new}
    The minimum time to convert a quantum state $\rho$ into a target $\sigma$ through Lindblad dynamics with $\|\mathcal{L} \|_{\mu=\infty, \nu=1} \leq 1$ (i.e. purely dissipative generators) is lower-bounded by
    \begin{equation}
    \label{eq:diss_new}
        T_{\mu=\infty, \nu=1}(\rho,\sigma) \geq D_{\infty}^{\rm diss}(\sigma|\rho):=\log\lambda_{\max}(\sigma^{-1/2}(\sigma^{1/2}\rho\sigma^{1/2})^{1/2}\sigma^{-1/2}),
    \end{equation}
where $\lambda_{\max}$ denotes the largest eigenvalue. For singular $\sigma$, regularize as $\sigma \mapsto \sigma+\varepsilon \mathbb{I}$ and take $\varepsilon\rightarrow 0$.
\end{theorem}
\begin{proof}
    In this purely dissipative case, the effective Hamiltonian is $H_\tx{eff}=iG$, so letting $A:=e^{G}\geq \mathbb{I}$, and using $||A||_{\infty}\leq e^{||G||_{\infty}}$, equation~\eqref{eq:first_relax} can be further relaxed to  
    \begin{equation}
        \widetilde T_{\mu=\infty,\nu=1}(\rho,\sigma) \geq  \inf_{A\geq\mathbb{I}} \log\|A\|_\infty \tx{ s.t }~A\sigma A-\rho \geq 0.
    \end{equation}
    This last inequality implies $A\sigma A\geq \rho \then \sigma^{1/2}A\sigma A\sigma^{1/2} = (\sigma^{1/2}A\sigma^{1/2})^2\geq \sigma^{1/2}\rho\sigma^{1/2} \then A\geq \sigma^{-1/2}(\sigma^{1/2}\rho\sigma^{1/2})^{1/2}\sigma^{-1/2}$ (and for non-invertible $\sigma$ one may use $\sigma+\varepsilon\mathbb{I}$ and then take $\varepsilon\ra 0$). Thus, $T_{\mu=\infty,\nu=1}(\rho,\sigma)\geq \widetilde T_{\mu=\infty,\nu=1}(\rho,\sigma)\geq \lambda_\tx{max}(\sigma^{-1/2}(\sigma^{1/2}\rho\sigma^{1/2})^{1/2}\sigma^{-1/2})$.
\end{proof}


Note that the matrix $\sigma^{-1/2}(\sigma^{1/2}\rho\sigma^{1/2})^{1/2}\sigma^{-1/2}$ is the geometric mean of $\sigma^{-1}$ and $\rho$~\cite{PuszWoronowicz1975,BhatiaJainLim2019}, which is often denoted as $\sigma^{-1}\# \rho$. For an alternative interpretation of such bound in the field of optimal transport, we refer the reader to Appendix~\ref{app:Transport}. Interestingly, $D_{\infty}^{\rm diss}$ does not only exhibit the boundary effect for decreasing ranks, but also a stronger one at the level of supports.

\begin{corollary}
\label{coro 1}
    If $\operatorname{supp}(\rho)\cap\ker(\sigma)\neq\{0\}$ then $D_{\infty}^{\rm diss}(\sigma|\rho)=\infty$.
\end{corollary}
\begin{proof}
Set $\sigma_\varepsilon=\sigma+\varepsilon\mathbb{I}$ and
$A_\varepsilon=\sigma_\varepsilon^{-1/2}
(\sigma_\varepsilon^{1/2}\rho\,\sigma_\varepsilon^{1/2})^{1/2}
\sigma_\varepsilon^{-1/2}$. Then $A_\varepsilon\geq 0$ and
$A_\varepsilon\sigma_\varepsilon A_\varepsilon=\rho$. Since
$\sigma_\varepsilon>0$, this implies
$\operatorname{supp}(A_\varepsilon)=\operatorname{supp}(\rho)$. Take a (normalized) state $\ket{\psi}\in\operatorname{supp}(\rho)\cap\ker(\sigma)$ (which exists if such an intersection is non-empty)
and define $\ket{\phi}=A_\varepsilon^{+}\ket{\psi}\in\operatorname{supp}(\rho)$,
where $A_\varepsilon^{+}$ is the pseudoinverse, so that
$A_\varepsilon\ket{\phi}=\ket{\psi}$. Note that $\ket{\phi}$ is not normalized, we define its norm $||\phi|| = \sqrt{\bra{\phi}\ket{\phi}}$.

On the one hand, $\bra{\phi}\rho\ket{\phi}\geq r_{\min}||\phi||^2$, where $r_{\min}$ is the smallest nonzero eigenvalue of $\rho$. On the other hand, $\bra{\phi}\rho\ket{\phi}
=\bra{\psi}\sigma_\varepsilon\ket{\psi}=\varepsilon$. Then $\varepsilon\geq r_{\min}\|\phi\|^2$, and therefore
\begin{equation}
1= ||\psi||=\|A_\varepsilon\ket{\phi}\|
\leq \lambda_{\max}(A_\varepsilon)\,\|\phi\|
\leq \lambda_{\max}(A_\varepsilon)\sqrt{\varepsilon/r_{\min}} .
\end{equation}
Hence $\lambda_{\max}(A_\varepsilon)\geq\sqrt{r_{\min}/\varepsilon}\to\infty$
as $\varepsilon\to 0^+$.

\end{proof}

\begin{figure}[h]
    \centering
    \includegraphics[width=0.6\linewidth]{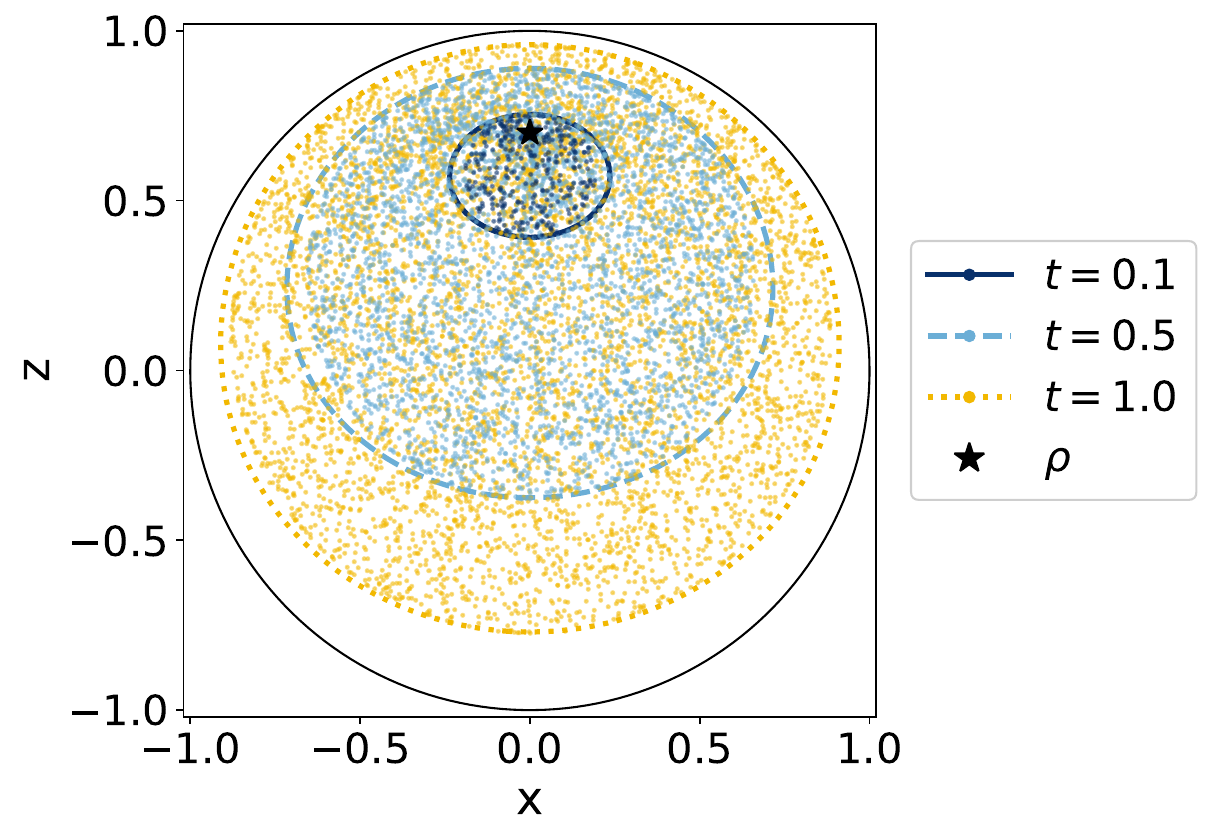}
    \caption{Reachable sets for purely dissipative Lindblad dynamics in the $xz$ plane of the Bloch ball, starting from $\rho=\operatorname{diag}(0.87,0.15)$ (star). The lines are the bound $D_\infty^{\rm diss}(\sigma|\rho)=t$ of Theorem~\ref{thm_diss_new} for $t=0.1$ (solid), $t=0.5$ (dashed) and $t=1$ (dotted). The dots are the states $e^{t\mathcal{L}/||\mathcal{L} ||_{\infty,1}}\rho$ reached at the same times (same colors) by uniformly randomly generated dissipative Lindbladians $\mathcal{L}$.}
    \label{fig:dissonly}
\end{figure}

In Figure~\ref{fig:dissonly}, we compare the time bound derived in Theorem~\ref{thm_diss_new} with exact realizations of Lindblad dynamics for a qubit, in order to assess the usefulness of the bound.
We observe that despite the relaxations involved in deriving the expression~\eqref{eq:new_N}, the proposed bound remains reasonably tight, particularly along the classical direction (the $z$-axis) and in the long-time regime. \\

The next result compares the bounds $D^{\rm diss}$ and $D^{\rm spect}$ and establishes when do they coincide, i.e., when does Hamiltonian dynamics provide an advantage for the conversion.

\begin{corollary}
    $D_{\infty}^{\rm diss}(\sigma|\rho)\geq D_{\infty}^{\rm spec}(\sigma|\rho)$, with equality if the maximum below is finite and 
    \begin{equation}
       \left( \max_i\frac{\lambda_i^\downarrow(\rho)} {\lambda_i^\downarrow(\sigma)}\right) \sigma -\rho\geq 0.
    \end{equation}
    In particular, if $[\rho, \sigma] = 0$, the condition above becomes:
    \begin{equation}
    \label{eq:classequal}
        \max_{i} \frac{\lambda_i(\rho)} {\lambda_i(\sigma)}\leq \max_i\frac{\lambda_i^\downarrow(\rho)} {\lambda_i^\downarrow(\sigma)},
    \end{equation}
    where $\lambda_i(\rho)$ and $\lambda_i(\sigma)$ have the same corresponding eigenvector. 
\end{corollary} 
\begin{proof}
Consider first $\sigma$ full-rank and let $A=\sigma^{-1/2}(\sigma^{1/2}\rho\sigma^{1/2})^{1/2}\sigma^{-1/2}$. Since $\rho\geq A\sigma A$, then $\lambda_i^\downarrow(\rho)\leq\|U\|^2_\infty\lambda_i^\downarrow(\sigma)$ yielding $D_\infty^{\rm spec}\leq D_\infty^{\rm diss}$. The singular case is addressed analogously with the regularized $\sigma+\varepsilon\mathbb{I}$, in the limit $\varepsilon\ra 0$.
\end{proof}

Interestingly, even in the classical setting, where \([\rho,\sigma]=0\) and a classical dynamics connecting the two states always exists, Hamiltonian dynamics can still provide an advantage in accelerating the evolution. This occurs whenever the corresponding eigenvalue vectors do not fall on the same permutation chamber of the simplex -- the ratios violate~\eqref{eq:classequal} -- and a Hamiltonian exists that permutes them until they do.

\subsection{Balanced dynamics \texorpdfstring{($\mu = \nu $)}{(mu = nu)}} 

An intermediate situation appears when the both the Hamiltonian and dissipative contributions are taken into account for the cost of the generator in a ``balanced'' manner: with equal prefactors $\mu=\nu$ (for simplicity taken to be $1$). In this case, the cost of a generator is $\|\mc{L}\|_{\mu=1,\nu=1}= \|H\|_\infty+\|G\|_\infty\geq \|H_\tx{eff}\|_\infty$ and introducing $U:=e^{-iH_\tx{eff}}$, it is easy to see that $\|U-\mathbb{1}\|_\infty \leq \|H_\tx{eff}\|_\infty$. Furthermore, $G\geq 0 \then U^\dg U\leq \mathbb{I}$, so a lower bound to the conversion time is given by the following minimization over matrices $U$,
\begin{align}\nonumber
    \widetilde T_{\mu=1,\nu=1}(\rho,\sigma)&=\inf_{H_\tx{eff}=H+iG}\|H\|_{\infty}+\|G\|_{\infty}  \ \tx{s.t.} \ G\geq 0, \ \sigma-e^{-iH_\tx{eff}^\dg}\rho e^{iH_\tx{eff}}\geq 0\\
    &\label{eq:new_N}\geq \inf_{U}\|U-1\|_{\infty}  \ \tx{s.t.} \ U^\dg U\leq \mathbb{I}, \ \sigma-U\rho U^\dg\geq 0
\end{align}
While \eqref{eq:new_N} does not enjoy a closed form solution, it leads to useful lower bounds.


\begin{theorem}
\label{thm:M}
    Consider initial and target states $\rho$ and $\sigma$, and any effect operator $0\leq M \leq \mathbb{I}$. The following expression on the expected values $\langle M \rangle_\rho =  \mathrm{Tr}(M\rho)$ and $\langle M \rangle_\sigma =  \mathrm{Tr}(M\sigma)$ provides a lower bound to the minimum conversion time through Lindblad dynamics with $\|\mathcal{L} \|_{\mu = 1, \nu = 1}\leq 1$,
\begin{equation}\label{eq:measurement-gap}
     T(\rho,\sigma)_{\mu = 1, \nu = 1}\geq  D_{\infty}^M(\sigma|\rho):=\sqrt{\mathrm{Tr}(M\rho)} - \sqrt{\mathrm{Tr}(M\sigma)}
\end{equation}
\end{theorem}

\begin{proof}
Let $U:=e^{-iH_\tx{eff}}$ be the optimal solution of the minimization \eqref{eq:new_N}, so that $T_{\mu=1,\nu=1}(\rho,\sigma) \geq \|U-1\|_\infty$. Note that the expectation value of an operator $M$ in the states $\rho,\sigma$ can be expressed in terms of the Hilbert-Schmidt norm $\|\cdot\|_2:=\sqrt{\tx{Tr}(|\cdot|^2)}$ as
\begin{equation}
    \begin{cases}
        \langle M\rangle_\rho:=\|\sqrt{M}\sqrt{\rho}\|_2^2\\
        \langle M\rangle_\sigma:=\|\sqrt{M}\sqrt{\sigma}\|_2^2 \geq \|\sqrt{M}U\sqrt{\rho}\|_2^2
    \end{cases}
\end{equation}
By the triangular inequality, $\|\sqrt{M}(1-U)\sqrt{\rho}\|_2\geq\|\sqrt{M}\sqrt{\rho}\|_2-\|\sqrt{M}U\sqrt{\rho}\|_2\geq \sqrt{\langle M\rangle_\rho}-\sqrt{\langle M\rangle_\sigma}$. Now, if $M$ is an effect operator, $\|\sqrt{M}\|_\infty\leq 1$, so the Hölder inequality on the LHS gives $\|1-U\|_\infty \geq \|\sqrt{M}(1-U)\sqrt{\rho}\|_2$, and the content of the Theorem follows.

\end{proof}

In contrast to previous results, this bound depends on minimal data -- the expected values $\langle M \rangle_\rho$ and $\langle M \rangle_\sigma$ -- rather that the full specification of the initial and final states. The Theorem is thus slightly stronger: the bound not only rules out the transformation from $\rho$ to $\sigma$, but also to any target state having the same expectation value of $M$ as $\sigma$, provided the initial state has the same expectation value of $M$ as $\rho$. 
Furthermore, while the bound does not capture by itself the boundary effect, it can be combined with the result of Theorem \ref{eq:thmgral} -- which, applying for arbitrary Hamiltonian dynamics covers also the present situation -- to obtain the joint bound:
\begin{equation}\label{eq:optimized-bound}
    D^{\rm best}_{\infty}:=\max(D^{\rm spec}_\infty,\max_{0\leq M \leq \mathbb{I}}D^{\rm M}_\infty ).
\end{equation}

We conclude this subsection by summarizing in Table~\ref{tab:different bounds} the bounds derived thus far.

\begin{table}[h!]
    \centering
    \begin{tabular}{c|c|c|}
       $\mu \backslash \nu $  & $1$ & $\infty$
       \\
       \hline 
        $0$ & $D^{\rm spec}_{\infty}(\sigma|\rho)$~Thm.~\ref{eq:thmgral}~\cite{BaumgartnerNarnhofer2008II}& $0$~if~$\mathrm{spect}(\rho)=\mathrm{spect}(\sigma)$  \\
             \hline 
         $1$ & $D^M_{\infty}(\sigma|\rho)$~Thm.~\ref{thm:M}& \cite{Gyhm2024}  \\
              \hline 
          $\infty$ & $D^{\rm diss}_{\infty}(\sigma|\rho)$~Thm.~\ref{thm_diss_new} & \cellcolor{gray!25}
    \end{tabular}
    \caption{Time-conversion bounds for different extremal values of the weights $\mu, \nu$ presented in this work, and in the literature.}
    \label{tab:different bounds}
\end{table}

For completeness, we mention that the Hamiltonian case, without dissipation ($\mu = 1, \nu = \infty$) was addressed in~\cite{Gyhm2024}, in the context of quantum batteries, which provides the bound $T_{\mu=1, \nu = \infty}(\rho, \sigma)\geq  \mathrm{arcos}\left(\min_i |\bra{\rho_i}\ket{\sigma_i}|\right)$, where $\rho = \sum_i\lambda_i\ket{\rho_i}\bra{\rho_i},\sigma = \sum_i\lambda_i\ket{\sigma_i}\bra{\sigma_i} $ are two iso-spectral states. Note that $T_{\mu = 1, \nu = \infty}$ is symmetric due to reversibility of Lindblad dynamics. This property is lost as soon as $\nu<\infty$.

\subsection{General weighted dynamics (arbitrary \texorpdfstring{$\mu, \nu$}{mu, nu})}
Next, we address the case of arbitrary $\mu, \nu$ for the weighted norm \eqref{eq: resource_norm}. Note that by the homogeneity of $T$ on the weights, $T_{k\mu,k\nu}=kT_{\mu,\nu}$, we may just consider the one-dimensional family $\mu,\nu$ such that $\mu + \nu = 1$. 
\begin{lemma}
    For fixed states $\rho, \sigma$, the function $\widetilde T_{\mu,1-\mu}(\rho, \sigma)$ defined in~\eqref{eq:first_relax} is concave in $\mu$.
\end{lemma}
\begin{proof}
For every feasible pair $(G,H)$, the function
$(1-\mu)\|G\|_\infty+\mu\|H\|_\infty$
is affine in $\mu$. Since the feasible set is independent of $\mu$,
$T_{\rho,\sigma}(\mu)$ is the pointwise infimum of affine functions.
Hence, it is concave in $\mu$.
\end{proof}

The concavity of $\widetilde T$ allows to formalize a weighted conversion bound from the knowledge of its behavior at the extremal cases and in the ``balanced'' setting, which constitutes the central result, unifying previous bounds of the paper.

\begin{theorem}
\label{thm:main}
    If $\operatorname{rank}\rho>\operatorname{rank}\sigma$, Theorem~\ref{eq:thmgral} rules out a finite-time conversion $\rho\ra\sigma$ via Lindblad dynamics with $\|\mathcal{L}\|_{\mu, 1-\mu}\leq 1$ for any $\mu\in[0,1]$. Otherwise, the minimum time to achieve this is bounded from below by
    \begin{equation}\label{eq:weighted-qubit-test}
        T_{\mu, 1-\mu}(\rho,\sigma)\geq 
        \begin{cases}
            (1-2\mu)\,D^{\rm spec}_\infty(\sigma|\rho)+\mu\, D^{\rm best}_{\infty}(\sigma|\rho), & 0\le\mu\le\tfrac12,\\[4pt]
            (1-\mu)\,D^{\rm best}_{\infty}(\sigma|\rho), & \tfrac12\le\mu\le1,
        \end{cases}
    \end{equation}
\end{theorem}

\begin{proof}
By concavity of $\widetilde T$, it suffices to bound it at three values of $\mu$:
\begin{enumerate}
\item $\widetilde T_{0,1}(\rho,\sigma)\ge D^{\rm spec}_\infty$, since $\|e^{H_{\rm eff}}\|_\infty\le e^{\|G\|_\infty}$.
\item $T_{\tfrac12,\tfrac12}(\rho,\sigma)\ge\tfrac12 D^{\rm best}_\infty$, since $\tfrac12(\|G\|_\infty+\|H\|_\infty)\ge\tfrac12\|H_{\rm eff}\|_\infty\ge\tfrac12D^{\rm best}_\infty$.
\item $T_{1,0}(\rho,\sigma)\ge0$.
\end{enumerate}
Then, for $0\le\mu\le\tfrac12$,
$\widetilde T_{\mu,1-\mu}\ge(1-2\mu)\widetilde T_{0,1}+2\mu\,\widetilde T_{\tfrac12,\tfrac12}\ge(1-2\mu)D^{\rm spec}_\infty+\mu D^{\rm best}_\infty$.
For $\tfrac12\le\mu\le1$,
$\widetilde T_{\mu,1-\mu}\ge(2-2\mu)\widetilde T_{\tfrac12,\tfrac12}+(2\mu-1)\widetilde T_{1,0}\ge(1-\mu)D^{\rm best}_\infty$.
\end{proof}

\begin{figure}[H]
    \centering
    \includegraphics[width=0.85\linewidth]{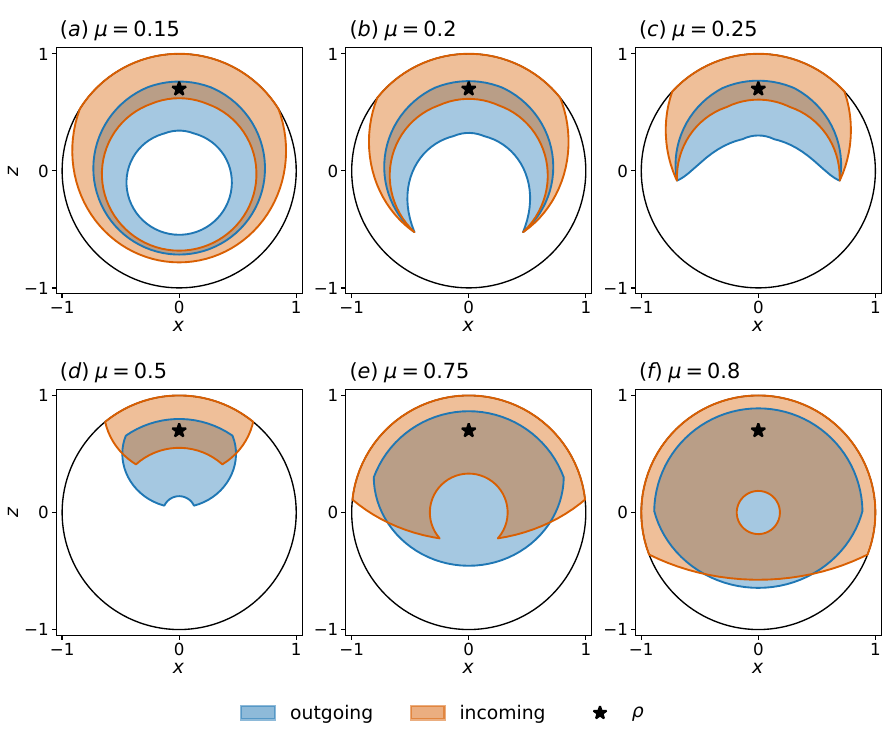}
     \caption{Outer bounds on the outgoing (blue) and incoming (orange) sets in the $xz$-section of the Bloch ball for $\rho=\operatorname{diag}(0.85,0.15)$ (star), $t=0.1$ fixed, and different allocation weights $\mu$. The contours use the result~\eqref{eq:weighted-qubit-test}, with the measurement bound~\eqref{eq:measurement-gap} optimized numerically over all effects $M$ as in~\eqref{eq:optimized-bound}.}
     \label{fig:qubitsets}
 \end{figure}

Let us now illustrate Theorem~\ref{thm:main} for the qubit case $N=2$. In particular, in Figure~\eqref{fig:qubitsets}, we display the outer bounds of the outgoing and incoming reachable sets $\mathcal{S}^{+}(\rho) = \{\sigma ~\mathrm{s.t.}~T(\rho, \sigma)\leq 1 \}, \mathcal{S}^{-}(\rho) = \{\sigma ~\mathrm{s.t.}~T(\sigma,\rho)\leq 1 \}$ derived from the $\tilde{T}_{\mu, 1-\mu}(\rho, \sigma)$, that as we remind the reader, lower bounds the minimum-time function $T(\rho, \sigma)$.

To begin with, in Figure~\ref{fig:qubitsets}, we notice that the outer approximations of the ingoing and outgoing sets are different, which reflect the irreversibility of Lindblad dynamics. In particular, the plots illustrate the asymmetry between purity-increasing and purity-decreasing processes: reducing the purity of a state, corresponding to moving towards the center of the Bloch ball, is less costly than increasing it. For small values of weight $\mu$, corresponding to a regime in which Hamiltonian dynamics is relatively inexpensive, the reachable sets exhibit a characteristic ring-like shape [see panel $(a)$]. As $\mu$ increases, Hamiltonian evolution becomes more costly, and the ring gradually deforms into a moon-shaped region [see panels $(b)$-$(c)$]. Finally, as $\mu$ approaches one [panels $(d)$-$(e)$], the reachable sets expand to fill the entire Bloch ball. This is due to the decreasing relative cost of dissipative dynamics, which, given sufficient resources, allows any state in the Bloch ball to be connected to any other.

Although Figure~\ref{fig:qubitsets} displays the conversion sets for the illustrative qubit case $N=2$, the results are not limited to this setting and can be applied to open quantum systems of arbitrary dimension $N$. Moreover, our combined bound~\eqref{eq:weighted-qubit-test} do not rely on full tomography of the state but just its spectrum (Theorem~\ref{eq:thmgral}) and expectation values over experimentally accessible observables $M$ (Theorem~\ref{thm:M}). In Appendix~\ref{app:criteriaqudits}, we discuss how having knowledge of the minimal eigenvalues and a single expectation value is enough to provide rigorous time-conversion bounds.

\section{Conclusions}
\label{sec:conclus}

In this work, we propose a family of weighted infinity norms~\eqref{eq: resource_norm} that quantify the cost of implementing Lindblad dynamics by assigning prescribed prices to the Hamiltonian and dissipative contributions. For a fixed norm, corresponding to a fixed resource budget, we establish lower bounds on the minimum time required for quantum state conversion. 

To this end, we formulate a relaxed version of the minimum-time problem by separating the Lindblad evolution into a non-Hermitian component and its complementary contribution. This approach allows us to derive analytical quantum speed limits for mixed states of arbitrary dimensions, expressed in terms of well-established quantities that can be related to entropic measures and divergences. The latter are particularly relevant for capturing boundary effects arising in quantum evolutions that decrease the rank of the state. Several of the derived bounds can also be adapted to scenarios in which only partial information about the quantum states is available. In the final part of the paper, we combine various bounds using simple concavity arguments to obtain a unified bound that captures both boundary effects and the Hamiltonian cost associated with rotating the quantum state. Remarkably, this framework provides a quantitative characterization of the interplay between Hamiltonian and dissipative resources in quantum speed limits by allowing different prices to be assigned to each contribution.

In outlook, it would be enticing to explore more fine-grained ways to normalize the Lindblad generator, for instance by constraining the spectrum of the GKLS generator~\cite{Chruściński2026}, instead of its norm, as well as the use of such speed limits as a witnesses of non-Markovianity.  \\

\noindent\textbf{AI Statement}.We used AI models from OpenAI and Anthropic to help prepare some figures and to check and revise the proofs.\\

\noindent\textbf{Acknowledgments}.~We thank Dariusz Chruściński, Karol Horodecki, Oskar Prośniak and Dániel Virosztek for discussions. We acknowledge financial support by the European Union under ERC Advanced Grant TAtypic, Project No. 101142236.

\appendix

\section{Asymmetry and boundary effect in replacer Lindblad dynamics}
\label{app:mechmodel}

In a qubit scenario we illustrate how, even if Hamiltonian contributions to the replacer dynamics of Section~\ref{sec:prelims} are allowed, the boundary effect and asymmetry of the minimum-time function persist.

Consider initial and target qubit states $\rho$ and $\sigma$, with respective Bloch vectors $\textbf{r}$ and $\textbf{s}$. We allow Lindbladians with replacer dissipators and a Hamiltonian contribution $H=\boldsymbol\omega\cdot\boldsymbol\sigma/2$ -- $\boldsymbol{\sigma}$ being the vector of Pauli matrices -- with $\kappa + \|\boldsymbol{\omega}\|$ bounded. If the fastest allowed Lindbladian converting $\rho$ into $\sigma$ has replacer strength $\kappa$, target $\xi$ and Hamiltonian $\boldsymbol{\omega}$, the master equation and its Bloch representation read
\begin{equation}
  \dot\rho=-i[H,\rho]+\kappa(\xi-\rho),\qquad
  \dot{\mathbf r}=\boldsymbol\omega\times\mathbf r +\kappa(\mathbf u-\mathbf r).
\end{equation}
In an interaction picture defined with respect to the Hamiltonian piece ($\rho_I:= e^{iHt}\rho e^{-iHt}$ and $\xi_I=e^{iHt}\xi e^{-iHt}$) the corresponding interaction-picture Bloch vectors are just rotated ($\textbf{r}_I=R_{\boldsymbol{\omega}t}\textbf{r}$, and $\textbf{u}_I=R_{\boldsymbol{\omega}t}\textbf{u}$), so the Lindblad equation is $\dot{\mathbf r}_I= \kappa(\mathbf u_I-\mathbf r_I)$ and, from it,
\begin{equation}
    \tfrac{d}{dt}|\textbf{r}| = \kappa(\textbf{u}\cdot \tfrac{\textbf{r}}{|\textbf{r}|} - |\textbf{r}|) \leq \kappa(1-|\textbf{r}|) \Rightarrow T(\rho,\sigma)\geq \frac{1}{\kappa}\int_{|\textbf{r}|}^{|\textbf{s}|}\frac{ds}{1-s} = \frac{1}{\kappa}\log\left(\frac{1-|\textbf{r}|}{1-|\textbf{s}|}\right)
\end{equation}
Hence, we see that in the limit where $\sigma$ is taken in the boundary ($|\textbf{s}|\rightarrow 1$), the minimum-time function diverges. From this, the non-symmetric character of $T(\rho,\sigma)$ is apparent, since $T(\rho,\sigma)$ diverges for such $\sigma$ and mixed $\rho$, whereas the converse time $T(\sigma,\rho)$ is always lower bounded by $\kappa\log\lambda_\tx{max}(\rho^{-1/2}\sigma\rho^{-1/2})$, the time needed to effected without employing the Hamiltonian resources which, for mixed $\rho$ and pure $\sigma$, is finite.

\section{Theorem~\ref{thm_diss_new} and optimal transport of normal distributions}
\label{app:Transport}

The quantity $D_{\infty}^{\rm diss}(\sigma|\rho)$ can be interpreted as the log-max-eigenvalue of the Bures--Wasserstein transport map for positive definite covariance matrices~\cite{BhatiaJainLim2019}. To do so, we consider two probability distributions $P_\sigma(y)$, $P_X(y)$ over the random variable $y\in \mathbb{R}^N$, which are parametrized by the matrices $\sigma$ and $X$ respectively. We want to find the optimal map $A:y\mapsto A(y)$, such that if $y\sim P_\sigma(y)$, then $A(y)\sim P_X(y)$ and minimizes the total transport cost: 
\begin{equation}
\int |y-A(y)|^2dP_\sigma(y) dy
\end{equation}
Brenier's theorem~\cite{Brenier1991} tells us that the optimal map is a gradient of a certain convex function $V$, $A(y) = \nabla V(y)$. In particular, the Jacobian of the optimal map is symmetric and positive semidefinite, $\nabla A(y)\geq 0$.

Let us now consider multivariate normal distributions $P_\sigma(y)= \mathcal{N}(\mathbf{0},\sigma), P_X(y)= \mathcal{N}(\mathbf{0},X)$, which has mean zero and covariance matrix $\sigma, X$ respectively. Assume that $\sigma$ and $X$ are real symmetric and positive definite. The positive definite solution of $A\sigma A=X$ maps the centered Gaussian with covariance $\sigma$ to the one with covariance $X$ by $y\mapsto Ay$. Since $Ay$ is the gradient of the convex function $y\mapsto y^\top Ay/2$, Brenier's theorem identifies the following map as the unique quadratic-cost optimal transport up to $P_\sigma$-null sets.
\begin{equation}
    A(y) = \sigma^{-1/2}(\sigma^{1/2}X\sigma^{1/2})^{1/2}\sigma^{-1/2}y
\end{equation}
This observation relies on the fact that real density matrices can also be interpreted as covariance matrices of multivariate Gaussian distributions. This allows us to establish a connection between quantum divergences and classical optimal transport. It would be interesting to investigate the interpretation of Lindblad dynamics at the level of covariance matrices, and to understand what kind of evolution they induce on the associated normal probability distributions. \\ 

\section{Bounds on conversion time from partial information}
\label{app:criteriaqudits}

\begin{figure}[h]
    \centering   \includegraphics[width=0.65\linewidth]{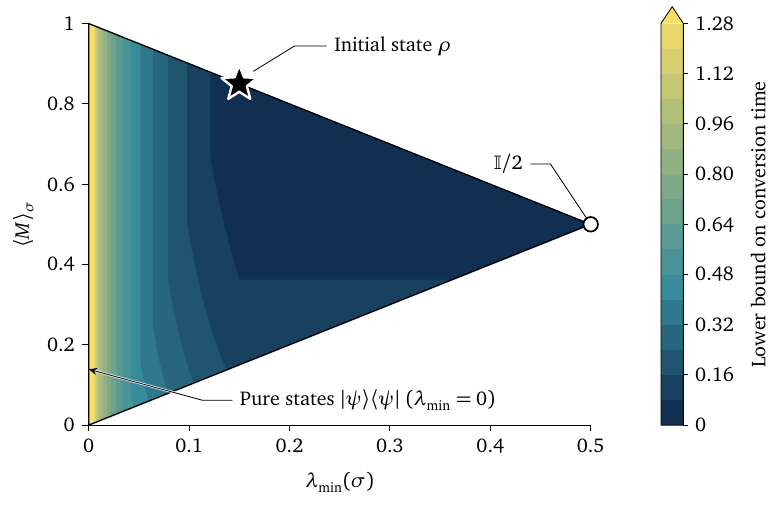}
    \caption{Lower bound on the time required to transform a state $\rho$ into $\sigma$ under Lindblad dynamics with generator norm $\mu=0.25$, $\nu=0.75$, as a function of $\lambda_{\min}(\sigma)$ and $\langle M\rangle_\sigma$, derived from~\eqref{eq:weighted-qubit-test}. The black star marks the initial state with $\lambda_{\min}(\rho)=0.15$ and $\langle M\rangle_\rho=0.85$. The triangle indicates the feasible region for qubits with rank-1 projector $M$, and the white dot indicates the maximally mixed state. The bound applies to arbitrary dimensions, where $\lambda_{\min}(\sigma)=0$ characterizes rank-deficient states rather than only pure states. } 
    \label{fig:diagram}
\end{figure}

In this Appendix, we demonstrate that even very limited information about the states at hand is sufficient to lower bound the time required for conversion under the norm constraint. From Theorem~\ref{eq:thmgral}, we see that in particular, 
\begin{equation}
    D^{\rm spect}_{\infty}(\sigma|\rho)\geq  \frac{1}{2}\max \left(0,\log\left(\frac{\lambda_{\min}(\rho)}{\lambda_{\min} (\sigma)}\right)\right),
\end{equation}
where $\lambda_{\min}$ indicates the smallest eigenvalue. On the other hand,\eqref{eq:measurement-gap} only depends on the expectation value against a fixed operator $M$. We combine both pieces of information to derive a lower bound of the time to convert any state $\rho$ compatible with $\lambda_{\min}(\rho), \langle M \rangle_{\rho} = \mathrm{Tr}(M\rho)$ to a target state $\sigma$ with properties $\lambda_{\min}(\sigma), \langle M \rangle_{\sigma} = \mathrm{Tr}(M\sigma)$ given the Lindblad resource $||\mathcal{L} ||_{\mu, 1-\mu}\leq 1$. We depict such a bound in Figure~\ref{fig:diagram}.   

From Figure~\ref{fig:diagram}, it is clear that the most expensive operation is to prepare rank-deficient states $\lambda_{\min} (\sigma)\to 0$. Besides this fact, it is also costly (in terms of Hamiltonian cost) to decrease the expectation value of $M\geq 0$. Our framework provides a unified picture of these two costs as a function of its relative price $\mu$. \\

\bibliographystyle{apsrev4-2}
\bibliography{biblio}

\end{document}